\documentclass[lettersize,conference]{IEEEtran}
\usepackage{amsmath,amsfonts}
\usepackage{pifont}

\newcommand{\circlednum}[1]{%
  \ifcase#1\or
    \ding{172}% ①
  \or \ding{173}% ②
  \or \ding{174}% ③
  \or \ding{175}% ④
  \or \ding{176}% ⑤
  \fi
}
\usepackage{algorithmic}
\usepackage{algorithm}
\usepackage{array}
\usepackage[caption=false,font=normalsize,labelfont=sf,textfont=sf]{subfig}
\usepackage{textcomp}
\usepackage{stfloats}
\usepackage{url}
\usepackage{verbatim}
\usepackage{graphicx}
\usepackage{subcaption}
\usepackage{cite}
\usepackage{xcolor} 
\begin{document}

%\title{DOCENT: Redundancy-Enabled Energy-Efficient Digital CiM for Ternary Neural Network Acceleration}

\title{DOCENT: \underline{Do}n't-\underline{C}are States-\underline{En}hanced Digital Compute-in-Memory for Efficient \underline{T}ernary Neural Network Acceleration}

% \author{Mahmudul Hasan and Sumeet Kumar Gupta ~\IEEEmembership{Staff,~IEEE, \\
%         ff}

\author{Mahmudul Hasan and Sumeet Kumar Gupta~\IEEEmembership{Staff,~IEEE} \\
    \textit{School of Electrical and Computer Engineering, Purdue University, West Lafayette, IN 47907, USA}

        % <-this % stops a space
% \thanks{This paper was produced by the IEEE Publication Technology Group. They are in Piscataway, NJ.}% <-this % stops a space
\thanks{Manuscript received December 25, 2026.}}

% The paper headers
\markboth{Journal of \LaTeX\ Class Files,~Vol.~14, No.~8, August~2021}%
{Shell \MakeLowercase{\textit{et al.}}: A Sample Article Using IEEEtran.cls for IEEE Journals}

% \IEEEpubid{0000--0000/00\$00.00~\copyright~2021 IEEE}

\maketitle
\begin{abstract}
  Ternary neural networks (TNNs) are becoming popular for various deep neural network (DNN) workloads due to low power and acceptably high inference accuracy. Further, digital computing-in-memory (DCiM) has shown promise to accelerate multiply-and-accumulate (MAC) operations in DNNs, but is plagued by energy and area inefficiencies associated primarily with the adder trees. To mitigate these adder tree inefficiencies for TNNs, we propose Don't-Care-States-Enhanced Ternary Digital CiM (DOCENT) where we take advantage of an unused state of ternary weight to propose energy-latency-area-optimized adder trees. We design DOCENT adders utilizing the don't care states to produce 3-bit sums without carry propagation. We utilize the DOCENT adders in adder trees based on ripple-carry-adders (RCA) and carry-save adders (CSA) to reduce the area, energy and delay. For a macro utilizing ${64 \times 64}$ CiM sub-arrays, DOCENT$-$RCA (DOCENT$-$CSA) achieves 19.2\% (15.5\% -- 18.5\%) reduction in area, 25.5\% (26.6\% -- 36.4\%) energy savings and 18\% lower delay (comparable to moderately higher latency) relative to the respective standard design. Further, we evaluate the system-level implications of the DOCENT approach for ternary vision transformer DeiT-Tiny and ResNet-18. DOCENT designs improve TOPS/W by up to 1.17$\times$ and TOPS/mm$^{2}$ by up to 1.19$\times$ over their baselines across both workloads.

 % Compared with the standard RCA baseline, the optimized CSA adder trees are 14.6\%--29.2\% faster. Array-level simulations of the DOCENT- and CSA-based designs show a 16.2\%--25.3\% reduction in latency, along with lower energy consumption.and we show their area, energy, and latency benefits. We also show a software simulation for ternary weight and ternary activation and TWNs for the similar workloads and present their accuracy.  achieving a peak of 594.5 TOPS/W, 215.5 TOP/W for ViT-B, and ResNet-18 respectively.
\end{abstract}

\vspace{0.25cm}


\section{Introduction}

Deep neural networks (DNNs) have achieved immense success in multiple domains such as image recognition, speech processing, and natural language understanding; however, their substantial computational and memory requirements pose significant challenges for their deployment in energy-constrained edge platforms. In this regard, ultra-low precision DNNs such as Ternary Neural Networks (TNNs) have shown immense promise in addressing the energy/latency/storage challenges in artificial intelligence (AI) accelerators, achieving high accuracy in both computer vision tasks \cite{jain2020tim} and natural language processing (such as Microsoft's BitNet \cite{wang2023bitnetscaling1bittransformers}). Moreover, recent advancements in AI models \cite{angelslim, prismml2026bonsai27b} shows that ternary weights considerably reduces memory footprint and computation needs while maintaining high accuracy for certain tasks, especially for edge devices.

TNNs quantize the weights to \{-1, 0, 1\} and use either ternary \cite{li2016ternary} or higher precision activations \cite{zhu2016trained}. While ternary weights reduce storage and computational complexity, their deployment on conventional DNN accelerators based on von Neumann architectures still faces a fundamental bottleneck. The physical separation of memory and compute units induces substantial energy and latency overheads, as weight and activation data must repeatedly shuttle between memory and processing units, leading to the ``memory wall" problem.  To mitigate these limitations, computing-in-memory (CiM) has emerged as a promising paradigm by embedding computation directly within memory arrays. In fact, the advantages of CiM are further augmented when it is combined with ultra-low-precision architectures \cite{ankit2019puma, shafiee2016isaac}.

Despite the advantages of ultra-low precision CiM, they are fraught with various challenges. Analog CiM, while offering high energy efficiency, is sensitive to hardware non-idealities \cite{negi2024hcimadclesshybridanalogdigital}, which deteriorate the sense margins and impair inference accuracy \cite{sun2023survey}. Digital CiM (DCiM) has emerged as a robust design option \cite{9365766}, but incurs a sizeable hardware overhead due to the adder trees.

This ``adder wall" challenge has motivated several optimization efforts, and the promising results of these works have established a foundation for further progress. Works such as \cite{9365766} utilize standard full-adders in the adder trees (employing 4-bit ripple carry adders (RCAs) at the first stage and 10-bit RCAs at the final stage) establishing the feasibility of digital CiM. \cite{mori20234nm} utilizes signed carry look-ahead (CLA) adders to increase throughput but authors uses a similar setup in the first stage akin to \cite{9365766} while using 12-bit RCAs at the final stage. To reduce power and area, \cite{lee202212nm} proposes a look-up-tables (LUTs) by replacing multipliers and adders in the early adder stages. Authors in \cite{he2022rram} optimize the adder trees by substituting the first stage of the adder tree with an approximate OR gates in place of half-adders while using an sparse-aware algorithm to manage the approximation error caused by the OR gates. \cite{oh2023d6cim} employs transmission gate (TG) based compressor adder tree designs to reduce 4-bit RCAs while using 23-bit RCA at the final stages. This design needs additional inverters in-between to restore the slew (that is degraded due to several TGs in series for 4-b, 6-b, 8-b, and 23-b RCAs). Due to higher precision RCAs, these work incurs notable area, energy, and latency. Other works propose pass-gate and transmission gate-based implementations to reduce transistor count \cite{lin2023dimca}. \cite{sridharan2024ps} reduced the number of full adders and half adders by using carry save adders (CSAs). Despite these efforts, adder tree area and energy costs remain a persistent challenge.

\begin{figure*}[t]
    \centering
    \includegraphics[width=1\linewidth]{dohadofa_circle1.jpg}
  \caption{(a)-(c) Standard implementation of different adder tree stages, (d)-(f) The proposed Don't Care states enabled DOCENT adder tree stages with DOHA and DOFA, (g) Truth table of DOCENT adders with corresponding Boolean expressions of (h) DOHA, and (i) DOFA.}
  \label{fig:DOCENT_adders}
\end{figure*}

In this work, we alleviate the ``adder wall" challenges for TNNs, to which end, we propose Don't-Care-State-Enhanced DCiM (DOCENT). The key idea is to leverage the inherent unused state in ternary representation of the weights to optimize the design of adders (referred to as the DOCENT adders) in the two's complement domain. We utilize this opportunity to reduce the energy footprint and latency at each stage of RCA-based adder tree, leading to overall power-performance-area (PPA) improvements of the macro/sub-array. In addition, we utilize DOCENT adders in CSA based adder trees to attain energy, area and in some cases, latency  improvements compared to standard CSA adder trees. The key contributions of this work are summarized as follows:

\begin{itemize}
\item We propose DOCENT adders that harness the unused state of ternary signals to reduce PPA. We utilize DOCENT adders to design two types of adder trees for ternary weight and ternary activations: (1) RCA$-$based and (2) CSA$-$based. 

\item We conduct a thorough post-layout simulation analysis of a ternary DCiM macro based on 6T SRAMs with integrated ternary scalar multipliers and DOCENT RCA and CSA adder trees, and establish the advantages and trade-offs of the proposed designs. 

\item We perform a system-level analysis of DOCENT designs with ternary AI workloads considering ternary weights with (1) ternary and (2) {4-bit/8-bit} activations and show the energy and compute density benefits over standard accelerators.

\end{itemize}

\section{RCA-based DOCENT Adder Trees}\label{sec:Section II}

For ternary weights $\in \{-1, 0, 1 \}$, the scalar products produced by each ternary cell $\in \{-1, 0, 1 \}$ (or $\{11, 00, 01 \}$ in the two's complement form) if (i) the inputs are ternary $\in \{-1, 0, 1 \}$ \cite{6810470}, or (ii) the inputs have a higher precision and are bit-streamed as binary signals \cite{wang2023bitnetscaling1bittransformers}, as required for DCiM. Thus, there is a don't-care state (10) in the inputs to the adder tree, which we utilize in the design of the DOCENT adders and DOCENT-RCA trees. 

\subsection{The First Stage of the Ripple Carry Adder Tree}

\begin{figure}
    \centering
    \includegraphics[width=1\linewidth]{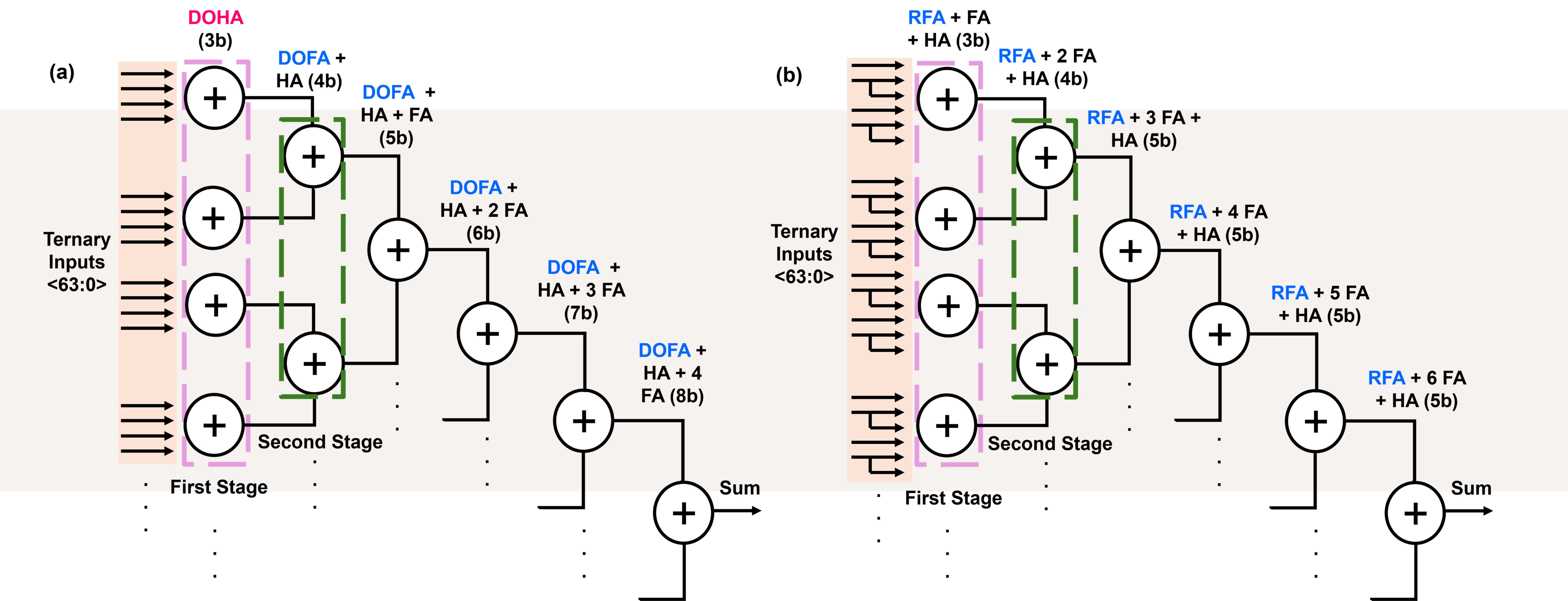}
    \caption{(a) DOCENT$-$RCA adder trees, and (b) RCA baseline adder trees.}
    \label{fig:adder_tree_comparisons}
\end{figure}

Let $A_1A_0$ and $B_1B_0$ ($\in$  $\{11, 00, 01 \}$) be the two ternary scalar products to be added by the first stage of the RCA-based adder tree. In a standard RCA adder tree, the first stage comprises 3-bit adders which take sign-extended ternary scalar products ($A_1A_1A_0$ and $B_1B_1B_0$) as inputs to produce a 3-bit output ($S_2, S_1, S_0$). Note, the output carry bit from the last adder is discarded; hence this implementation can be optimized by using a reduced full adder (RFA) for the most significant bit, which only produces the sum bit (i.e. no carry) (Fig. \ref{fig:DOCENT_adders} (a)). 

However, we note that the don't-care `10' state in the ternary regime can be used to further optimize the adder design. The key idea is to leverage the don't care states for the simplification of the logic functions that directly compute ($S_2, S_1, S_0$) i.e. without using a 3-bit ripple-carry adder.  As shown in the truth table in Fig. \ref{fig:DOCENT_adders} (g), relatively simpler logic functions can be obtained for $S_2$, $S_1$ and $S_0$ due to the don't care state (Figs. \ref{fig:DOCENT_adders} (h)--(i)). Since this design takes two trits (ternary signals) as inputs and produces a 3-bit sum, we refer to it as the DOCENT-half adder or DOHA. 

DOHA is designed with a combination of CMOS and transmission gates (TG).  For the control signal of the TG logic, we use $P_1$, where $P_1 = A_1 \oplus B_1$.  Utilizing the don't-care states, we optimize the truth table for DOHA to obtain (1) $S_2 = S_1 = S_0 = P_0$ (for $P_1 = 1$) and (2) $S_2 = A_1$, $S_1 = A_0 B_0$ and $S_0=P_0$ (for $P_1 = 0$). Here, $P_0 = A_0 \oplus B_0$. We ensure that the transmission gate (TG) based circuits are sandwiched between CMOS gates to avert loss of drivability due to sequential TG circuits. 

\begin{figure*}
    \centering
    \includegraphics[width=1\linewidth]{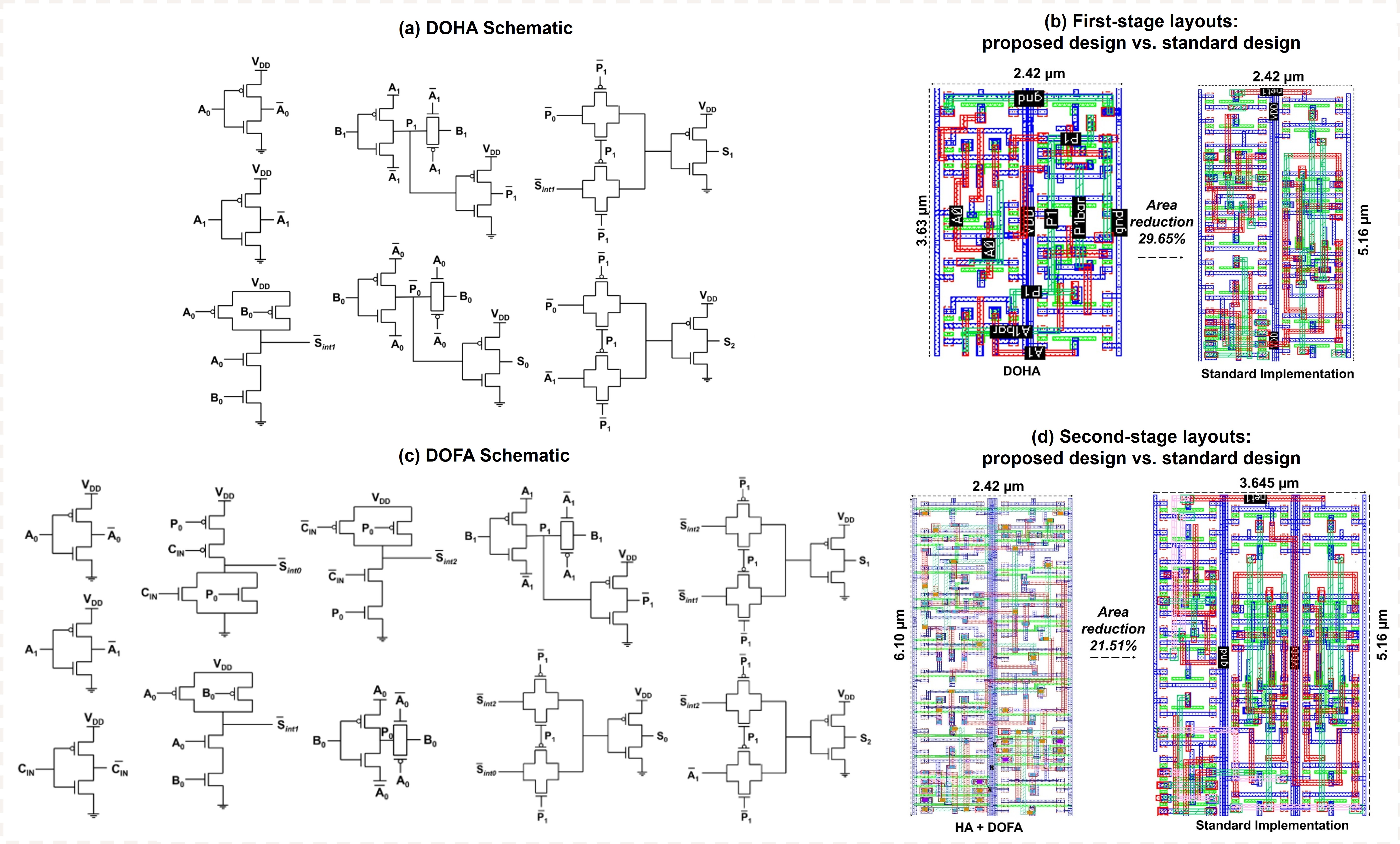}
    \caption{(a) Schematic of the proposed DOCENT half adder (DOHA) (b) layout of DOHA (used in the first stage of the RCA-adder tree) compared with the first stage adder of the standard design, (c) schematic of the proposed DOCENT full adder (DOFA) and (d) layout of HA+DOFA (used in the second stage of the RCA-adder tree) compared with the second stage adder of the standard design.}
    \label{fig:layout}
\end{figure*}

DOHA requires 32 transistors as opposed to 54 transistors for standard implementation (which uses standard half adders (HA), full adders (FA), and RFA). For fair and consistent comparison, both the proposed and standard designs use the same TG based XOR, and drive the adder output with an inverter. This reduction in transistor count achieved by DOHA yields around 29.65\% layout area savings (Fig. \ref{fig:layout} (b)).

\subsection{Subsequent Stages of the Ripple Carry Adder Tree}

Interestingly, the don't-care-states-enabled savings are not limited to the first stage of the adder trees, but can be utilized for subsequent stages as well. In other words, the effect of the unused state of the scalar products trickles to the subsequent stages of the adder tree by limiting the range of the inputs of each stage. For example, for the second stage of the adder tree, the input range is from -2 through +2 (110 to 010) instead of the full range of -4 to +3 (for a 3-bit signal). Similarly, for the third stage, the input range is -4 through +4 (1100 through 0100). In general, for the $k^{th}$ stage of the adder tree, the ($k+1$)-bit input ranges from $-2^{k-1}$ to $2^{k-1}$ (rather than the full range of $-2^k$ to $2^{k}-1$). This reduced range of inputs of each adder tree stage leads to two important observations.
\begin{enumerate}
    \item The first two MSBs of the inputs of each stage have the don't-care state of 10. In other words, the first two MSBs can only be 00, 01 and 11 (but never 10).
    \item The first two MSBs of the inputs is 01 only for the maximum input of $2^{k-1}$. For this input, all subsequent bits are 0. For all the other inputs, the first two MSBs are either 11 or 00.
\end{enumerate}

These two observations enable a significant optimization of the adders in all the stages. Based on observation 1, we propose that the addition of the 2 MSBs are carried out using the more optimal DOCENT design, while the addition of all the other bits are is conducted with standard HAs and FAs. 

To enable this, the DOCENT design needs to be altered to take in the carry-in input from the previous bit. This is shown in Fig. \ref{fig:DOCENT_adders}(e), wherein the truth table considers the $C_{in}$ bit in addition to the two 2-bit (1-trit) inputs. We refer to this design as DOCENT full adder or DOFA (Fig. \ref{fig:DOCENT_adders} (i)). For $C_{in} = 0$, DOFA logic is the same as DOHA. For $C_{in} = 1$, observation 2 leads to even larger number of don't care states, which helps in further optimization of the DOFA logic. To explain this further, recall that 01 in the 2 MSBs occurs when all the subsequent tail bits are 0. This implies that the carry-out generated by these tail bits (which is $C_{in}$ for DOFA) is guaranteed to be 0. In other words, for the DOFA logic, $C_{in} = 1$ and either input being `01' is a don't-care state. Note that these don't-care states are in addition to the one associated with the input of `10'.  

Overall, these properties lead to significant simplification of the DOFA logic. Based on this, we design DOFA as shown in (Fig. \ref{fig:layout} (c)). Following a similar TG+CMOS based design (as in DOHA), we design DOFA for the last 2 MSBs. Considering $P_1$ as the control signal for the TG logic, we optimize the DOFA design to obtain (1) $S_2 = S_1 = S_0 = C_{in}' P_0$ (for $P_1 = 1$) and (2) $S_2 = A_1$, $S_1 = A_0 B_0$ and $S_0=C_{in} + P_0$ (for $P_1 = 0$). The proposed DOFA requires {46} transistors, as opposed to the standard implementation (2 FAs + RFA) needing {66} transistors.
 
As an example, for the second stage of the adder tree, the proposed design (DOFA with HA) needs 58 transistors (Fig. \ref{fig:DOCENT_adders} (e)). In contrast, the standard implementation takes 1 HA + 2 FA + 1 RFA constituting 78 transistors. This leads to area savings of around 21.51\% for the second stage (Fig. \ref{fig:layout}(d)). DOFA is used in all the stages of the adder tree. For example for an n-bit adder, the first (n-2) bits use standard implementations (HA and (n-3) FAs) while the last 2 MSBs use DOFA. As a result, we achieve area benefits in every stage of adder tree. Figs. \ref{fig:adder_tree_comparisons} (a)--(b) shows both DOCENT$-$RCA and RCA baseline adder tree architecture. We will quantify the energy-latency-area benefits of DOCENT designs in Sections IV and V.

\section{CSA-based DOCENT Adder Trees}\label{sec:Section III}

\begin{figure*}[t]
    \centering
    \includegraphics[width=1    \linewidth]{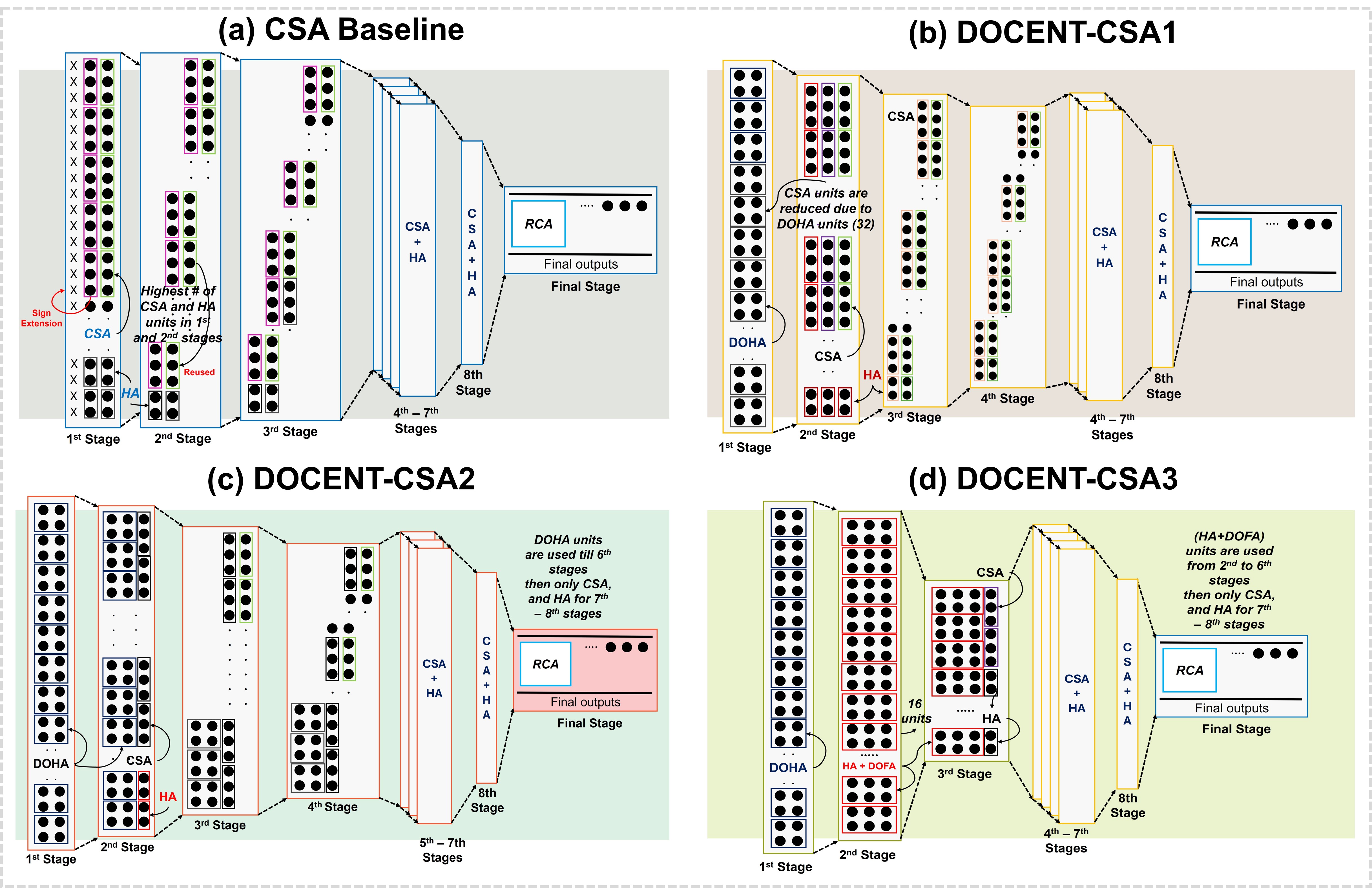}
    \caption{CSA based adder tree implementations with (a) CSA baseline design, (b) DOHA at the first stage of adder tree with CSA at later stages, (c) DOHA at the first and intermediary stages of adder tree coupled with CSA, and (d) DOHA at the first stage of the adder tree, HA+DOFA at the intermediary stages with CSA (here dots represents bit, $\times$ represents sign-extension).}
    \label{fig:csa}
\end{figure*}

CSA-based adder trees are promising alternatives to RCA-based designs because they offer lower latency by eliminating carry propagation at every stage. Interestingly, the proposed DOHA and DOFA designs achieve a similar objective for 3-bit two's-complement addition by generating the outputs in a single step, without requiring carry propagation. This raises the question of whether DOHA/DOFA designs can be leveraged to augment conventional CSA adder trees. We investigate this design opportunity in this section. The central idea is to selectively and judiciously incorporate DOCENT adders into the CSA tree to reduce its structural complexity and, consequently, achieve improvements in the overall PPA.  

We propose three variants of CSA adder trees augmented by DOCENT adders (henceforth referred to as DOCENT$-$CSA). The first design (DOCENT$-$CSA1)  utilizes DOHA in the first stage while using a simplified CSA to carry out the rest of the addition. The second design (DOCENT$-$CSA2) builds upon the first one and replaces CSA with DOHA even in the later stages of the adder tree i.e. wherever the don't care states exist in the inputs. Finally, the third design (DOCENT$-$CSA3) utilizes HA+DOFA to compute the sum of 3-bit inputs wherever possible (along with DOHA in the first stage). We now describe each implementation in greater detail.

\subsection{DOCENT$-$CSA1}
DOCENT$-$CSA1 utilizes DOHA in the first stage followed by a CSA tree (Fig. \ref{fig:csa}(b)). For a column storing $N$ ternary weights, the first DOHA stage produces $N/2$ 3-bit outputs. (Here $N$ is considered an even number). Consequently, the subsequent CSA tree is considerably simpler than the conventional CSA tree (Fig. \ref{fig:csa}(a)), which takes $N$ 3-bit inputs (including the sign extension bits). As an example, for $N=64$, the first stage of DOCENT$-$CSA1 generates 32 3-bit outputs (96 bits in total), which are fed to the subsequent CSA tree. In contrast, the first stage of a conventional CSA tree produces 132 output bits, including sign-extension bits, which serve as inputs to the subsequent reduction stages. The use of DOHA in DOCENT$-$CSA1 incurs a slight (1.6\%) increase in transistor count in the first stage compared to the conventional CSA tree. However, the reduced number of input bits to the subsequent CSA tree results in a substantial (26.3\%) reduction in transistor count across the remaining CSA stages. It is noteworthy that the standard CSA tree is optimized to reuse the adders for processing sign extension bits, wherever possible. Consequently, DOCENT$-$CSA1 achieves an overall 19.74\% reduction in transistor count, translating into corresponding energy and area savings, as quantified later. 

\subsection{DOCENT$-$CSA2}
Next, we explore further opportunities to replace conventional adders in the intermediate stages of the CSA tree with DOHA, as illustrated in Fig. \ref{fig:csa}(c). To identify the opportunities for such replacement, we first examine the input bits for don't-care states (note that the first stage of DOCENT$-$CSA2 continues to employ DOHA adders, as in DOCENT$-$CSA1.). Similar to the analysis presented in Section~\ref{sec:Section II}, we find that the two MSBs exhibit this property from Stage 2 through Stage 6. Accordingly, we employ DOHA to perform the addition of these bits. Note that, unlike DOCENT$-$RCA, which employs DOFA for the two MSBs, DOCENT$-$CSA2 uses DOHA because carry propagation is absent in the CSA architecture. This implementation achieves a 15.36\% reduction in transistor count compared to the conventional CSA tree (i.e, CSA baseline). Although its transistor count is slightly higher than that of DOCENT$-$CSA1, DOCENT$-$CSA2 is expected to offer higher energy efficiency due to simpler CSA tree and lower wiring complexity (energy comparisons quantified later). 

\subsection{DOCENT$-$CSA3}
The final design explored employs DOHA in the first stage, as in the previous designs, and HA+DOFA units in the subsequent stages wherever applicable. The key idea is to allow a single level of carry propagation, thereby trading off a modest increase in latency for the potential to further reduce the number of FA cells. The HA+DOFA units perform the addition of 4-bit inputs, as discussed in Section~\ref{sec:Section II}, and are employed to add the three MSBs. This approach further simplifies the structure of the CSA tree. Overall, this design achieves a 15.88\% reduction in transistor count compared to the conventional CSA tree. Notably, it offers the largest reduction in transistor count (as well as $\approx86\%$ FA units reduction) in the later stages of the tree (Fig. \ref{fig:csa}(d)). The implications for energy, latency, and area are discussed later.

\section{Array-Level Comparison}

\subsection{Simulation Details}

\begin{figure*}
    \centering
    \includegraphics[width=1\linewidth]{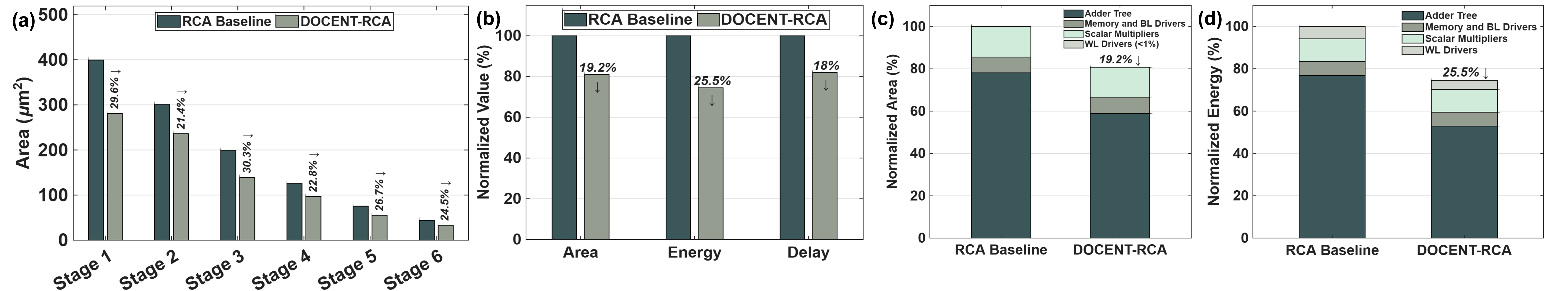}
    \caption{RCA based DOCENT design comparisons. (a) Area consumption in each stage of the adder tree, (b) overall macro performance metrics, (c)-(d) macro area and energy costs ((b)-(d) are normalized in terms of RCA baseline).}
    \label{fig:docent-rca}
\end{figure*}

\begin{figure}
    \centering
    \includegraphics[width=0.95\linewidth]{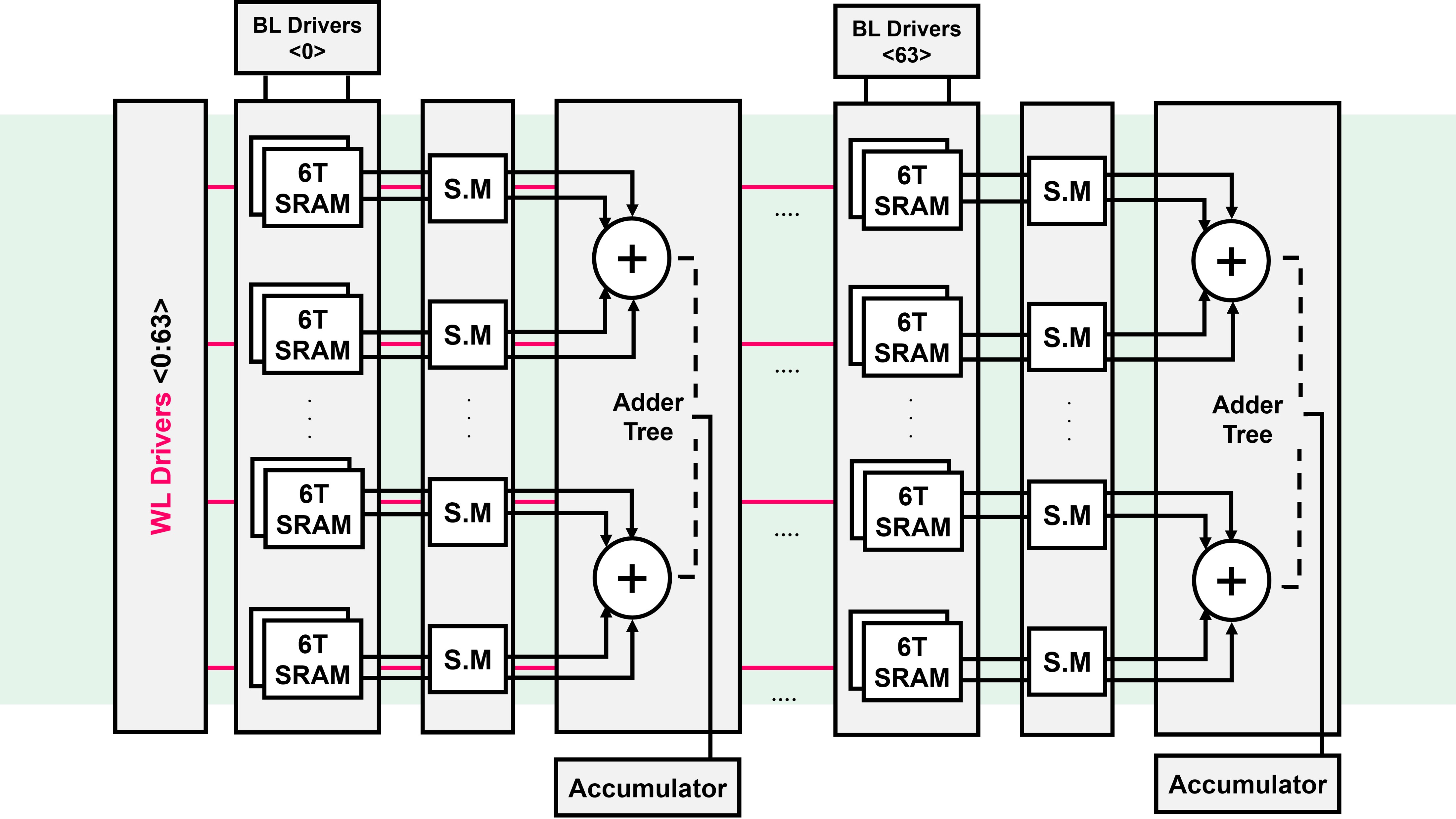}
    \caption{Ternary Digital CiM architecture for DOCENT and Baseline design.}
    \label{fig:docent_arch}
\end{figure}

To evaluate the proposed DOCENT adder trees, we design a digital CiM sub-array (Fig. \ref{fig:docent_arch}) with 64 x 64 ternary cells (with each cell comprising 2 6T SRAMs storing ternary weight $W_1W_0$ in the two's complement form), wordline/bitline drivers, input drivers, digital scalar multipliers (SM), and adder trees based on the proposed DOCENT and standard designs (for comparison). The SM accepts 2-bit inputs in the ternary two's complement form ($In_1In_0 = \{11,00,01\}$) and is designed to support multiplication of a ternary weight with a ternary activation (Fig. \ref{fig:docent_arch}). The two bits of the scalar product ($SP_1,SP_0$) are implemented as $SP_0$ = $In_0 W_0$ and $SP_1$ = $In_1 W_1' W_0$ + $In_1' In_0 W_1$. SM can be seamlessly extended to multiply ternary weights with bit-streamed input bits for higher precision activations by setting $In_1 = 0$.  The proposed DOCENT and baseline digital compute-in-memory (CiM) sub-arrays are implemented using the 45nm GPDK CMOS process \cite{cadence2019gpdk045} with minimum sized transistors and evaluated through post-layout simulations. The analyses are carried out for randomly programmed weights in the $64 \times 64$ sub-array and with 128 input vector combinations applied to obtain the average energy. 

%The sub-array post-layout simulation results are used in CiMLoop \cite{andrulis2024cimloop} to evaluate the system-level implications of all designs in the next Section. 

We first evaluate each of the DOCENT designs with respect to their baseline counterparts to understand the associated gains and trade-offs. This will be followed by a comparative analysis of all designs at the macro level. 

\subsection{RCA-Based DOCENT Design versus Standard RCA Design}
Let us begin by understanding the impact of using DOHA and DOFA on the area of each stage of the adder tree (Fig. \ref{fig:docent-rca} (a)). Stage 1 achieves $\sim 29.6 \%$ reduction in area due to the use of DOHA. Subsequent stages use DOFA and achieve $\sim 21.4 \% - 30.3 \%$ lower area. Overall, this yields 25\% area savings for the DOCENT adder tree. At the sub-array level (i.e., accounting for the bit-cells and other peripheral circuits), the proposed design achieves 19.2\% high area efficiency, with the adder tree consuming 58.9\% of the total area (as opposed to 78.1\% for the standard design - see Fig. \ref{fig:docent-rca} (c)).     

This area efficiency is translated to energy savings in the DOCENT design, yielding $\sim 25.5\%$ lower energy than the standard design at the sub-array/macro level. The DOCENT adder tree consumes $\sim 53\%$ energy of the overall sub-array energy (compared to  $\sim 77\%$ in the standard design), as illustrated in Fig \ref{fig:docent-rca} (d). One notable savings that we observe comes from the WL drivers. Since area-intensive adder trees are inserted between the columns of the memory array, the wordline (WL) energy in DCiM is considerably higher than in a standard memory array. By reducing the adder tree area, DOCENT-RCA also mitigates this overhead, achieving a 27.72\% reduction in WL driver energy due to lower wordline capacitance.

In addition, DOCENT design also exhibits reduced latency by reducing the carry propagation and in turn, delays of the critical paths. Overall, a sub-array utilizing the DOCENT adder tree exhibits 18\% lower delay than the baseline.

To sum up, the RCA-based DOCENT sub-array achieves 19.2\% lower area, 25.5\% lower energy and 18\% speed-up compared to the standard RCA-based design. 

\subsection{CSA-Based DOCENT Designs versus Standard CSA Design:}

\begin{figure*}
    \centering
    \includegraphics[width=1\linewidth]{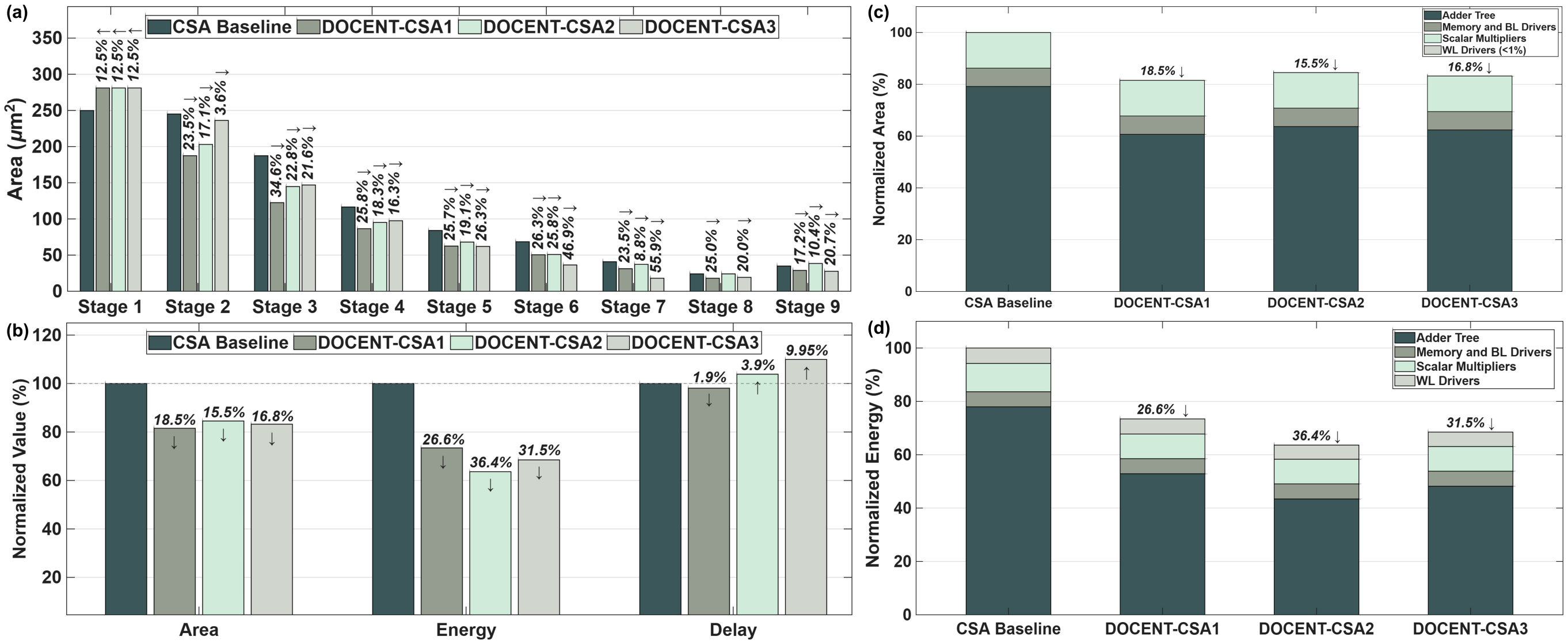}
    \caption{Performance analysis of CSA-based DOCENT designs . (a) Area consumption in each stage of the adder tree, (b) overall macro efficiency metrics, (c)-(d) macro area and energy costs ((b)-(d) are normalized in terms of CSA baseline).}
    \label{fig:docent-csa}
\end{figure*}

Let us first discuss the impact of utilizing DOHA and DOFA in the CSA tree in terms of the area implications for each stage. Fig. \ref{fig:docent-csa} (a) shows that using DOHA in the first stage leads to $\sim 12.5\%$ increase in the area in all the DOCENT$-$CSA designs due to a mild increase in the number of transistors (see Section III). However, the benefit of DOCENT$-$CSA designs primarily manifest in the later stages. 

Hence, for DOCENT$-$CSA1, stage area reduction ranging from $\sim 17.2\% - 34.6\%$ is observed as the use of DOHA in the first stage considerably simplifies the CSA tree. This leads to an overall area reduction of {$23.33 \%$} of the adder tree. This reduces the fraction of area occupied by the adder tree in the sub-array to $\sim 60.7\%$ (from $\sim 79.2\%$ for the standard CSA subarray - see \ref{fig:docent-csa} (c)), yielding the total sub-array area reduction of 18.5\%. (Fig. \ref{fig:docent-csa} (b)).  

DOCENT$-$CSA2 also exhibits a reduction in the area of stages 2 and beyond (\ref{fig:docent-csa} (a)) ranging from $10.4\% - 25.8\%$ (compared to the CSA baseline), but the reduction is lower than DOCENT$-$CSA1. This is primarily due to lower number of area-efficient HAs in DOCENT$-$CSA2 compared to DOCENT$-$CSA1 due to partial replacement of standard adders with DOHA in later stages. Nevertheless, compared to the baseline, the adder tree area is reduced by {19.53\%}, leading to an overall reduction in the sub-array area by 15.5\% (Fig. \ref{fig:docent-csa} (b)).    

Similar trends in area reduction are observed for DOCENT$-$CSA3. This design exhibit a much larger area efficiency in the later stages with area savings as large as 55.9\% (for stage 7 - Fig. \ref{fig:docent-csa} (a)). The overall adder tree area reduces by {21.22\%} with respect to the baseline, yielding 16.8\% area savings at the sub-array level.

Let us now discuss the energy comparison. Our results in Figs. \ref{fig:docent-csa} (b,d) show that DOCENT$-$CSA1, DOCENT$-$CSA2 and DOCENT$-$CSA3 achieve 26.6\%, 36.4\% and 31.5\% lower energy compared to the baseline CSA design at the sub-array/macro level. The primary reasons for higher energy efficiency of the DOCENT designs include the following: (i) Energy consumption of DOHA is comparable to an FA despite its richer functionality ({DOHA requires only 13.8\% more energy than a FA}). DOCENT$-$CSA designs use smaller number of FA + DOHA compared to the FA units in the standard design. For instance, DOCENT$-$CSA2 employs 27\% less FA+DOHA leading to an adder tree energy saving of $\approx 44.3\%$ compared to the CSA baseline, (ii) Higher energy efficiency of DOCENT designs also stems from lower complexity of the CSA tree which reduces the wiring complexity and the associated capacitances. Amongst the DOCENT designs, DOCENT$-$CSA2 exhibits the highest energy efficiency. Compared to DOCENT$-$CSA1, it employs more DOHA units leading the a more energy-optimized design. DOCENT$-$CSA3, on the other hand, also uses DOFA (which consumes more energy), which mildly offset the energy advantages. Nevertheless, all three design show significant energy savings with respect to the baseline.     

\begin{figure}
   \centering
   \includegraphics[width=0.80\linewidth]{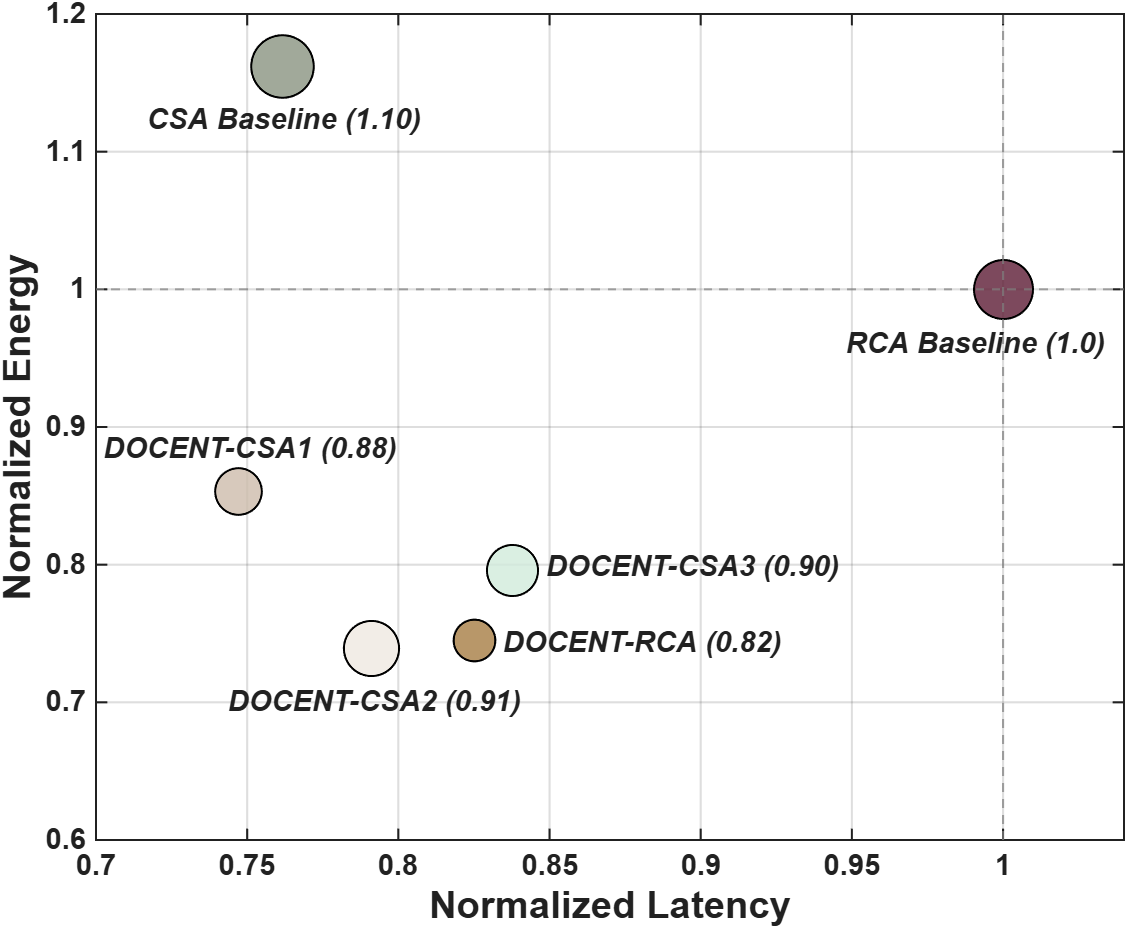}
   \caption{Macro-level comparisons of all designs. Here, area $\propto$ marker size with the normalized area annotated.}
   \label{fig:docent-rca-csa}
\end{figure}

    Finally, let us evaluate the delay of all the CSA designs (Fig. \ref{fig:docent-csa} (b)). There are two primary factors dictating the delay of DOCENT designs. First, the simplification of the CSA tree tends to lower the delay not only because of smaller number of gates but also because of reduced wiring complexity. Second, DOHA exhibits larger delay than a FA ({$\approx$ 3$\times$ than FA}), due to its richer functionality and more complex computation. This tends to increase the delay. Overall, DOCENT$-$CSA1 mildly outperforms the CSA baseline by 1.9\% primarily due to the former reason since DOHA is used only the first stage (Fig. \ref{fig:docent-csa} (b)). However, DOCENT-CSA2 shows mild ($3.9\%$) increase in latency. This is because of using larger numbers of DOHA units which increases the contribution of the latter effect. DOCENT$-$CSA3 shows further increase ($\approx9.95\%$) in latency since the use of (HA+DOFA) units operate with much richer functionality at the cost of moderate latency in the adder tree. The latency costs of DOCENT$-$CSA2 and DOCENT$-$CSA3 are far less than the energy and area benefits that these designs provide. On the other hand, DOCENT$-$CSA1 achieves improvements in energy, area as well as delay. DOCENT$-$CSA2 offers the highest energy efficiency while DOCENT$-$CSA1 yields the largest area savings.

% This is mainly because DOHA exhibits larger delay than FA ({$\approx$ 3$\times$ than FA}), which offsets the delay reduction of DOCENT$-$CSA1 due to the use of DOHA in the subsequent stages as well. Absence of reused outputs (i.e, second stages of adder tree in CSA baseline) in DOCENT variants and less expensive RCA chains at the final stages of the adder tree contributes to comparable to moderately higher latency. Recall that, DOHA outputs 3-bits, whereas (HA+DOFA) outputs 4-bits. To get the same results, we need a higher number of full adders that comes with complex wiring complexity in the adder tree and use of DOHA and DOFA in different stages of the adder tree suppresses it.

\subsection{Comparative Evaluation of All Designs}
We now put all the designs (RCA and CSA$-$based) together and evaluate their benefits and trade-offs in Fig. \ref{fig:docent-rca-csa}. All the metrics are at the sub-array/macro level. First, comparing the RCA$-$ and CSA$-$based baselines, we note the expected speed-up in the latter but at the cost of energy and area. All DOCENT designs achieve favorable energy-latency-area trade-offs compared to both baselines and beat the RCA$-$based baseline in all the metrics. Among the DOCENT designs, DOCENT$-$CSA1 achieves the lowest latency, DOCENT$-$RCA offer the lowest area and DOCENT$-$CSA2 provides the higher energy efficiency.

\section{System-Level Comparison}\label{sec:System}
\begin{figure*}
    \centering
    \includegraphics[width=1\linewidth]{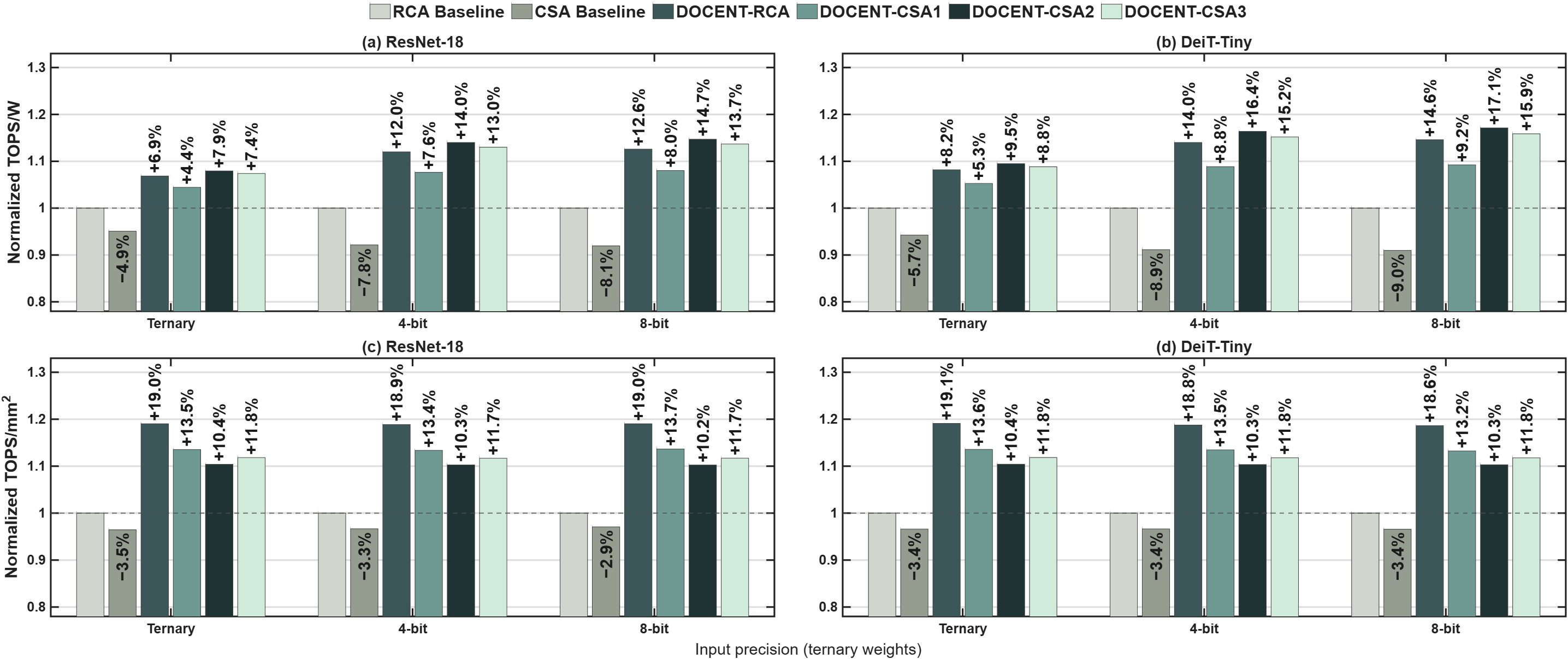}
    \caption{Normalized energy efficiency (TOPS/W) and compute density (TOPS/mm$^{2}$) of the
proposed DOCENT designs relative to the RCA baseline, for ResNet-18 and DeiT-Tiny on CIFAR-100
with ternary weights and ternary, 4-bit, and 8-bit inputs at $V_{\mathrm{DD}} = 1$\,V and
$f = 250$\,MHz: (a)~ResNet-18 TOPS/W, (b)~DeiT-Tiny TOPS/W, (c)~ResNet-18 TOPS/mm$^{2}$, and
(d)~DeiT-Tiny TOPS/mm$^{2}$. Labels give the percentage change over the RCA baseline.}
    \label{fig:system}
\end{figure*}

With an understanding of the macro-level benefits and trade-offs of the DOCENT designs, let us now turn our attention to their system-level implications. To quantify the $TOPS/W$ and $TOPS/mm^2$ improvements considering actual weight and activation traces, we conduct our analysis across (a) different networks (ResNet-18 and vision transformer based on the ternary DeiT-Tiny model~\cite{ftervit} on CIFAR-100), and (b) different activation precisions (ternary, 4-bit and 8-bit) with ternary weights. Starting from the baseline models available at~\cite{ftervit}-\cite{resnet18cifar100}, we obtain the ternary weights/4-bit/8-bit activations and ternary weights/activations variants by progressively lowering the input
precision~\cite{tervit}, fine-tuning each variant with knowledge distillation~\cite{kd} from its higher-precision counterpart. For the ternary weight/input vision transformer, we apply a Hadamard rotation to the inputs before quantization and fold it into the weights offline~\cite{robuq, bitnetv2}. With these, we obtain accuracy of $77.7\%$, $76.97\%$ and $70.01\%$ for ternary ResNet-18 with 8-bit, 4-bit and ternary activations, respectively. The corresponding values for DeiT-Tiny are $85.95\%$, $83.59\%$ and $70.74\%$. From the trained models at each precision, we extract the per-layer input and weight distributions during inference and map them in CiMLoop \cite{andrulis2024cimloop} to evaluate the DOCENT and baseline macros. 

 The architecture is modeled across four hierarchical levels: macro, tile, chip, and system. At the macro level, we utilize the sub-array level post-layout simulation results for energy, delay and area of the proposed DOCENT$-$RCA, and DOCENT$-$CSA$-$based digital SRAM CiM implementations (and the RCA/CSA baselines for comparison), with voltage-dependent energy scaling applied across all circuit components. Each macro processes activations bit-serially. For DNNs with ternary activations, the ternary inputs ($In_1In_0$) are applied in a single cycle. For other activation precisions, each bit of the input is streamed one by one, so an $N$-bit activation takes $N$ cycles. We use $V_{\mathrm{DD}} = 1$\,V and clock frequency $f = 250$\,MHz. At the tile level, eight macros are instantiated spatially, with the spatial mapping constrained to fully utilize the output channel dimension across the macro fanout. At the chip level, eight tiles are arranged spatially, and weights are pre-stored within the SRAM compute array under a weight-stationary dataflow \cite{9365766}. This eight-macro, eight-tile arrangement is used as a representative configuration for resource-constrained edge devices (the macro and tile counts are parameters and can be scaled). DRAM access energy is not considered in this analysis. A zero-energy placeholder memory buffer isolates arithmetic compute energy from weight data movement overhead. Placeholder memory buffers at the system boundary manage input and output data traffic required by the mapper to enforce correct temporal data movement semantics, without contributing to the reported energy figures. An on-chip global buffer (GLB) holds the input activations and distributes them to the spatially parallel macros throughout inference.

Fig.~\ref{fig:system} summarizes the results. Compared to the RCA baseline, the CSA baseline exhibits lower $TOPS/W$ and $TOPS/mm^2$ (despite lower latency) due to higher energy consumption and area of the adder tree in the latter (Fig.~\ref{fig:docent-rca-csa}). Across all workloads and input precisions (representative of different input/weight distributions), the DOCENT designs consistently outperform their
baselines. DOCENT-CSA2 achieves the highest energy efficiency in every configuration, improving
TOPS/W by 8\% to 17\% (over the RCA baseline), while DOCENT-RCA achieves the highest compute
density, improving TOPS/mm$^{2}$ by 18.6\%-19.1\% (compared to the RCA baseline).    

Amongst the DOCENT designs, the respective rankings for $TOPS/W$ and $TOPS/mm^2$ are as follows: DOCENT-CSA2 $>$ DOCENT-CSA3 $>$ DOCENT-RCA $>$ DOCENT-CSA1, and DOCENT-RCA $>$ DOCENT-CSA1 $>$ DOCENT-CSA3 $>$ DOCENT-CSA2  across all models. The results reveal a trade-off between energy efficiency and area. DOCENT-CSA2 offers the
best TOPS/W with a lower compute density than DOCENT-RCA, whereas DOCENT-RCA provides the highest
TOPS/mm$^{2}$ with an energy efficiency comparable to DOCENT-CSA2. Although DOCENT-CSA1 offers the second-highest compute density, it falls behind in terms of TOPS/W. DOCENT-CSA3 lies in between them, with energy efficiency close to DOCENT-RCA and DOCENT-CSA2 while providing the third highest compute density.

\section{Conclusion}
 We proposed don't-care-enhanced RCA$-$ and CSA$-$based adder trees for ternary digital CiM (DOCENT) that take advantage of the unused states in ternary representation. We designed DOCENT half-adders (DOHA) and DOCENT full-adders (DOFA) that show substantial reduction in transistor count compared to standard adders with the same functionality. We explored how DOHA and DOFA are used in each stage of the RCA-based adder tree for PPA improvements. Similarly, selectively and judiciously using DOCENT adders in CSA-based adder trees lead to simplification in the adder tree structure yielding significant energy and area savings. We also evaluate the system-level implications of DOCENT$-$RCA, and DOCENT$-$CSA-based designs and show a consistent improvement in TOPS/W and $\text{TOPS/mm}^2$ for ResNet18 and ternary vision transformer model DeiT-Tiny with ternary weights and ternary/4-bit/8-bit activations, evaluated on CIFAR100 dataset.

\bibliographystyle{IEEEtran}
\bibliography{mybib}

@ARTICLE{jain2020tim,
  author={Jain, Shubham and Gupta, Sumeet Kumar and Raghunathan, Anand},
  journal={IEEE Transactions on Very Large Scale Integration (VLSI) Systems}, 
  title={\text{TiM-DNN}: Ternary In-Memory Accelerator for Deep Neural Networks}, 
  year={2020},
  volume={28},
  number={7},
  pages={1567-1577},
  doi={10.1109/TVLSI.2020.2993045}}

@article{li2016ternary,
  author       = {Fengfu Li and
                  Bin Liu},
  title        = {Ternary Weight Networks},
  journal      = {CoRR},
  volume       = {abs/1605.04711},
  year         = {2016},
  url          = {http://arxiv.org/abs/1605.04711},
  eprinttype   = {arXiv},
  eprint       = {1605.04711},
}

@article{zhu2016trained,
  author       = {Chenzhuo Zhu and
                  Song Han and
                  Huizi Mao and
                  William J. Dally},
  title        = {Trained Ternary Quantization},
  journal      = {CoRR},
  volume       = {abs/1612.01064},
  year         = {2016},
  url          = {http://arxiv.org/abs/1612.01064},
  eprinttype   = {arXiv},
  eprint       = {1612.01064},
}

@inproceedings{ankit2019puma,
 title = {\text{PUMA}: A Programmable Ultra-efficient Memristor-based Accelerator for Machine Learning Inference},
 author = {Ankit, Aayush and Hajj, Izzat El and Chalamalasetti, Sai Rahul and Ndu, Geoffrey and Foltin, Martin and Williams, R. Stanley and Faraboschi, Paolo and Hwu, Wen-mei W and Strachan, John Paul and Roy, Kaushik and Milojicic, Dejan S.},
 year = {2019},
 isbn = {9781450362405},
 publisher = {Association for Computing Machinery},
 address = {New York, NY, USA},
 url = {https://doi.org/10.1145/3297858.3304049},
 doi = {10.1145/3297858.3304049},
 pages = {715–731},
 numpages = {17},
 booktitle = {Proceedings of the Twenty-Fourth International Conference on Architectural Support for Programming Languages and Operating Systems},
 location = {Providence, RI, USA},
 series = {ASPLOS '19}
}

@INPROCEEDINGS{shafiee2016isaac,
  author={Shafiee, Ali and Nag, Anirban and Muralimanohar, Naveen and Balasubramonian, Rajeev and Strachan, John Paul and Hu, Miao and Williams, R. Stanley and Srikumar, Vivek},
  booktitle={2016 ACM/IEEE 43rd Annual International Symposium on Computer Architecture (ISCA)}, 
  title={\text{ISAAC}: A Convolutional Neural Network Accelerator with In-Situ Analog Arithmetic in Crossbars}, 
  year={2016},
  volume={},
  number={},
  pages={14-26},
  doi={10.1109/ISCA.2016.12}}

@ARTICLE{sridharan2024ps,
  author={Sridharan, Amitesh and Saikia, Jyotishman and Anupreetham and Zhang, Fan and Seo, Jae-Sun and Fan, Deliang},
  journal={IEEE Solid-State Circuits Letters}, 
  title={\text{PS-IMC}: A 2385.7-TOPS/W/b Precision Scalable In-Memory Computing Macro With Bit-Parallel Inputs and Decomposable Weights for DNNs}, 
  year={2024},
  volume={7},
  number={},
  pages={102-105},
  doi={10.1109/LSSC.2024.3369058}}

@INPROCEEDINGS{oh2023d6cim,
  author={Oh, Jonghyun and Lin, Chuan-Tung and Seok, Mingoo},
  booktitle={ESSCIRC 2023- IEEE 49th European Solid State Circuits Conference (ESSCIRC)}, 
  title={\text{D6CIM}: 60.4-TOPS/W, 1.46-TOPS/mm2, 1005-Kb/mm2 Digital 6T-SRAM-Based Compute-in-Memory Macro Supporting 1-to-8b Fixed-Point Arithmetic in 28-nm CMOS}, 
  year={2023},
  volume={},
  number={},
  pages={413-416},
  doi={10.1109/ESSCIRC59616.2023.10268725}}

@INPROCEEDINGS{lee202212nm,
  author={Lee, Chia-Fu and Lu, Cheng-Han and Lee, Cheng-En and Mori, Haruki and Fujiwara, Hidehiro and Shih, Yi-Chun and Chou, Tan-Li and Chih, Yu-Der and Chang, Tsung-Yung Jonathan},
  booktitle={2022 IEEE Symposium on VLSI Technology and Circuits (VLSI Technology and Circuits)}, 
  title={A 12nm 121-TOPS/W 41.6-TOPS/mm2 All Digital Full Precision SRAM-based Compute-in-Memory with Configurable Bit-width For AI Edge Applications}, 
  year={2022},
  volume={},
  number={},
  pages={24-25},
  doi={10.1109/VLSITechnologyandCir46769.2022.9830438}}

@ARTICLE{lin2023dimca,
  author={Lin, Chuan-Tung and Wang, Dewei and Zhang, Bo and Chen, Gregory K. and Knag, Phil C. and Krishnamurthy, Ram Kumar and Seok, Mingoo},
  journal={IEEE Journal of Solid-State Circuits}, 
  title={DIMCA: An Area-Efficient Digital In-Memory Computing Macro Featuring Approximate Arithmetic Hardware in 28 nm}, 
  year={2024},
  volume={59},
  number={3},
  pages={960-971},
  doi={10.1109/JSSC.2023.3313519}}

@ARTICLE{he2022rram,
  author={He, Yifan and Yue, Jinshan and Feng, Xiaoyu and Huang, Yuxuan and Jia, Hongyang and Wang, Jingyu and Zhang, Lu and Sun, Wenyu and Yang, Huazhong and Liu, Yongpan},
  journal={IEEE Transactions on Circuits and Systems II: Express Briefs}, 
  title={An \text{RRAM-Based} Digital Computing-in-Memory Macro With Dynamic Voltage Sense Amplifier and Sparse-Aware Approximate Adder Tree}, 
  year={2023},
  volume={70},
  number={2},
  pages={416-420},
  doi={10.1109/TCSII.2022.3209872}}

@misc{negi2024hcimadclesshybridanalogdigital,
      title={HCiM: ADC-Less Hybrid Analog-Digital Compute in Memory Accelerator for Deep Learning Workloads}, 
      author={Shubham Negi and Utkarsh Saxena and Deepika Sharma and Kaushik Roy},
      year={2024},
      eprint={2403.13577},
      archivePrefix={arXiv},
      primaryClass={cs.AR},
      url={https://arxiv.org/abs/2403.13577}, 
}

@ARTICLE{sun2023survey,
  author={Sun, Wenyu and Yue, Jinshan and He, Yifan and Huang, Zongle and Wang, Jingyu and Jia, Wenbin and Li, Yaolei and Lei, Luchang and Jia, Hongyang and Liu, Yongpan},
  journal={IEEE Open Journal of the Solid-State Circuits Society}, 
  title={A Survey of Computing-in-Memory Processor: From Circuit to Application}, 
  year={2024},
  volume={4},
  number={},
  pages={25-42},
  doi={10.1109/OJSSCS.2023.3328290}}

@article{9365766,
  title={An 89TOPS/W and 16.3TOPS/mm2 All-Digital SRAM-Based Full-Precision Compute-In Memory Macro in 22nm for Machine-Learning Edge Applications},
  author={Yue-Der Chih and Po-Hao Lee and Hidehiro Fujiwara and Yi-Chun Shih and Chia-Fu Lee and Rawan Naous and Yu-Lin Chen and Chieh-Pu Lo and Cheng-Han Lu and Hirotoshi Mori and Wei-Chang Zhao and Dar Sun and Mahmut Ersin Sinangil and Yen-Huei Chen and Tan-Li Chou and Kerem Akarvardar and Hung-Jen Liao and Yih Wang and Meng-Fan Chang and Tsung-Yung Jonathan Chang},
  journal={2021 IEEE International Solid- State Circuits Conference (ISSCC)},
  year={2021},
  volume={64},
  pages={252-254},
}

@INPROCEEDINGS{mori20234nm,
  author={Mori, Haruki and Zhao, Wei-Chang and Lee, Cheng-En and Lee, Chia-Fu and Hsu, Yu-Hao and Chuang, Chao-Kai and Hashizume, Takeshi and Tung, Hao-Chun and Liu, Yao-Yi and Wu, Shin-Rung and Akarvardar, Kerem and Chou, Tan-Li and Fujiwara, Hidehiro and Wang, Yih and Chih, Yu-Der and Chen, Yen-Huei and Liao, Hung-Jen and Chang, Tsung-Yung Jonathan},
  booktitle={2023 IEEE International Solid-State Circuits Conference (ISSCC)}, 
  title={A 4nm 6163-TOPS/W/b $\mathbf{4790-TOPS/mm^{2}/b}$ SRAM Based Digital-Computing-in-Memory Macro Supporting Bit-Width Flexibility and Simultaneous MAC and Weight Update}, 
  year={2023},
  volume={},
  number={},
  pages={132-134},
  doi={10.1109/ISSCC42615.2023.10067555}}

@inproceedings{andrulis2024cimloop,
   title={\text{CiMLoop}: A Flexible, Accurate, and Fast Compute-In-Memory Modeling Tool},
   url={http://dx.doi.org/10.1109/ISPASS61541.2024.00012},
   DOI={10.1109/ispass61541.2024.00012},
   booktitle={2024 IEEE International Symposium on Performance Analysis of Systems and Software (ISPASS)},
   publisher={IEEE},
   author={Andrulis, Tanner and Emer, Joel S. and Sze, Vivienne},
   year={2024},
   month=May, pages={10–23} }

@INPROCEEDINGS{6810470,
  author={Parhami, B and others},
  booktitle={2013 Asilomar Conference on Signals, Systems and Computers}, 
  title={Arithmetic with binary-encoded balanced ternary numbers}, 
  year={2013},
  volume={},
  number={},
  pages={1130-1133},
  doi={10.1109/ACSSC.2013.6810470}}

@misc{wang2023bitnetscaling1bittransformers,
      title={\text{BitNet}: Scaling 1-bit Transformers for Large Language Models}, 
      author={Hongyu, W and others},
      year={2023},
      eprint={2310.11453},
      archivePrefix={arXiv},
      primaryClass={cs.CL},
      url={https://arxiv.org/abs/2310.11453}, 
}

@manual{cadence2019gpdk045,
  title        = {{GPDK045 Process Design Kit (PRD) Reference Manual, Revision 6.0}},
  author       = {{Cadence Design Systems}},
  organization = {Cadence Design Systems},
  address      = {San Jose, CA},
  year         = {2019}
}

@misc{angelslim,
      title={\text{AngelSlim}: A more accessible, comprehensive, and efficient toolkit for large model compression}, 
      author={Rui Cen and QiangQiang Hu and Hong Huang and Hong Liu and Song Liu and Xin Luo and Lin Niu and Yifan Tan and Decheng Wu and Linchuan Xie and Rubing Yang and Guanghua Yu and Jianchen Zhu},
      year={2026},
      eprint={2602.21233},
      archivePrefix={arXiv},
      primaryClass={cs.LG},
      url={https://arxiv.org/abs/2602.21233}, 
}

@misc{prismml2026bonsai27b,
  author = {{PrismML}},
  title = {Announcing Bonsai 27B: The First 27B-Class Model to Run on a Phone},
  year = {2026},
  month = {July},
  url = {https://prismml.com/news/bonsai-27b},
  note = {Accessed: 2026-09-05}
}

@misc{resnet18cifar100,
  author       = {Dadalto, Eduardo},
  title        = {{ResNet-18 trained on CIFAR-100}},
  howpublished = {Hugging Face model card},
  note         = {\url{https://huggingface.co/edadaltocg/resnet18_cifar100}},
  year         = {}
}

@misc{ftervit,
      title={FTerViT: Fully Ternary Vision Transformer}, 
      author={Szymon Ruciński and Pietro Bonazzi and Engin Türetken and Simon Narduzzi and Michele Magno and Nadim Maamari},
      year={2026},
      eprint={2605.21171},
      archivePrefix={arXiv},
      primaryClass={cs.CV},
      url={https://arxiv.org/abs/2605.21171}, 
}

@misc{tervit,
      title={TerViT: An Efficient Ternary Vision Transformer}, 
      author={Sheng Xu and Yanjing Li and Teli Ma and Bohan Zeng and Baochang Zhang and Peng Gao and Jinhu Lv},
      year={2022},
      eprint={2201.08050},
      archivePrefix={arXiv},
      primaryClass={cs.CV},
      url={https://arxiv.org/abs/2201.08050}, 
}

@misc{robuq,
      title={RobuQ: Pushing DiTs to W1.58A2 via Robust Activation Quantization}, 
      author={Kaicheng Yang and Xun Zhang and Haotong Qin and Yucheng Lin and Kaisen Yang and Xianglong Yan and Yulun Zhang},
      year={2026},
      eprint={2509.23582},
      archivePrefix={arXiv},
      primaryClass={cs.CV},
      url={https://arxiv.org/abs/2509.23582}, 
}

@misc{bitnetv2,
      title={BitNet v2: Native 4-bit Activations with Hadamard Transformation for 1-bit LLMs}, 
      author={Hongyu Wang and Shuming Ma and Furu Wei},
      year={2025},
      eprint={2504.18415},
      archivePrefix={arXiv},
      primaryClass={cs.CL},
      url={https://arxiv.org/abs/2504.18415}, 
}

@misc{kd,
      title={Distilling the Knowledge in a Neural Network}, 
      author={Geoffrey Hinton and Oriol Vinyals and Jeff Dean},
      year={2015},
      eprint={1503.02531},
      archivePrefix={arXiv},
      primaryClass={stat.ML},
      url={https://arxiv.org/abs/1503.02531}, 
}
\end{document}